\documentclass[conference,letterpaper,10pt]{IEEEtran}
\IEEEoverridecommandlockouts
\usepackage[T1]{fontenc}
\usepackage{graphicx}
\usepackage{booktabs}
\usepackage{multirow}
\usepackage{amsmath,amssymb}
\usepackage{xcolor}
\usepackage{tikz}
\usetikzlibrary{arrows.meta,positioning,fit,backgrounds}
\usepackage[hidelinks]{hyperref}
\usepackage{url}
\usepackage{balance}
\usepackage{siunitx}
\begin{document}

\title{mdx-MaaS: A Scalable AI Inference Service\\ on the Academic Cloud mdx}

\author{%
\IEEEauthorblockN{Toyotaro Suzumura\textsuperscript{1},
Atsushi Fukuda\textsuperscript{2},
Yuta Kanzawa\textsuperscript{2},
Hiroki Kanezashi\textsuperscript{2},
Emi Kawamura\textsuperscript{2}}
\IEEEauthorblockA{\textsuperscript{1}The University of Tokyo \qquad
\textsuperscript{2}Independent Researcher\\
\texttt{suzumura@acm.org}}}

\maketitle

\begin{abstract}
Universities and national computing centers increasingly run their own
large language model (LLM) inference services so that research data stays on
premises and open, locally developed models are available to every researcher.
We present mdx-MaaS, a model-as-a-service platform for open-weight models,
built on mdx, a virtualized academic IaaS cloud jointly operated by universities
and research institutes in Japan.
mdx-MaaS runs vLLM and llama.cpp on Kubernetes with Knative scale-to-zero and a
VM tier driven by the cloud's REST API, offers OpenAI- and Anthropic-compatible
APIs, a batch tier, and a chat interface with login through the GakuNin academic
identity federation, enforces per-key concurrency limits, and joins per-request
logs with vLLM OpenTelemetry spans and per-GPU counters. We describe the design,
its evolution from a public beta in January 2026 to a production service with
a catalog of open-weight chat, reasoning, vision-language, OCR, and embedding
models, and a 13-week production window (2.11\,M requests,
5.9\,B tokens, 32 users). We find that (i) traffic is predominantly programmatic, with scripts issuing
70--96\% of requests and research support and programming as the most common
tasks; (ii) long requests are dominated
by decode and, beyond 120\,s, by queueing and cold starts; and (iii) KV-cache pressure and preemption concentrated in a single model
operated near the memory limit. Capacity tests of a dense 33B and a
mixture-of-experts 32B-A3B model of the same family show a $3\times$ difference in
sustainable concurrency per GPU pair, which shaped the serving policy. We distill
lessons for operators of academic inference services.
\end{abstract}


\section{Introduction}
Research communities need dependable access to capable LLMs, but commercial
APIs move research data outside the institution, are metered per token, and give
the institution no control over model choice or availability. Self-hosting
open models, in turn, requires GPU capacity and serving expertise that individual
research groups rarely have. A growing number of universities and centers
therefore operate shared inference services: the Swiss AI Initiative's
OpenTela~\cite{yao2026opentela}, GWDG's SAIA~\cite{doosthosseini2026saia},
ALCF's FIRST~\cite{tanikanti2025first}, CSCS's managed inference on
Alps~\cite{conciatore2026beyond}, and Purdue's AnvilGPT and GenAI
Studio~\cite{rodenbeck2025purdue}, among others (Section~\ref{sec:related}).

This paper presents \emph{mdx-MaaS}, a model-as-a-service platform that the
University of Tokyo operates on \emph{mdx}~\cite{suzumura2022mdx}, a virtualized
IaaS cloud jointly operated by nine national universities and two national
research institutes. The service currently runs on the first mdx system, which
we call mdx I. Unlike the
Slurm-based designs above, mdx-MaaS runs on a general IaaS cloud where GPUs are
rented as virtual machines (VMs) through a REST API, so elasticity comes from
scaling Kubernetes pods to zero and starting and stopping VMs rather than from
batch jobs. It serves a catalog of open-weight models (e.g., gpt-oss, Gemma,
Qwen, LLM-jp, and DeepSeek-OCR) behind OpenAI- and Anthropic-compatible APIs,
with login through GakuNin, Japan's academic identity federation. This paper
covers the system as a whole, from design to production operation.

The paper reports the following, all based on production records;
no experiments were run specifically for this paper.
\begin{itemize}
\item \textbf{Design (Section~\ref{sec:design}).} The architecture of an
academic inference service on a shared IaaS cloud: two-tier elasticity,
federated identity and data policy, API compatibility, a batch tier, and a
telemetry pipeline that links requests to engine spans and GPU counters.
\item \textbf{Deployment experience (Section~\ref{sec:history}).} How the
service and its model catalog evolved from a public beta to production, and why automatic VM scaling was replaced by a weekly human decision.
\item \textbf{Production workload (Section~\ref{sec:workload}).} A 13-week
window (2026-08-31 to 2026-11-29) of 2.11\,M requests from 32 users, with
per-request latency, a queue/prefill/decode decomposition for 1.66\,M
span-matched requests, and LLM-classified request categories.
\item \textbf{Resource efficiency and capacity planning
(Sections~\ref{sec:efficiency} and~\ref{sec:capacity}).} Allocated versus used
GPU time and energy per model, engine pressure, and capacity tests that decided
which model variants to serve and how.
\item \textbf{Lessons (Section~\ref{sec:lessons})} for operators of academic
inference services.
\end{itemize}

\textbf{Relation to closest work.} Workload characterization of a multi-model academic service already
exists: OpenTela~\cite{yao2026opentela} analyzes a 16-month public trace from a deployment
that has served more than 1,000 researchers, and we do not claim to be the first academic production
trace. Our data complement it with a different design point (scale-to-zero on
IaaS rather than an overlay on Slurm and Kubernetes clusters), per-request time-to-first-token (TTFT) and
time per output token (TPOT) with span decomposition, a national
federated-login population. We do not propose a new
serving mechanism; mdx-MaaS composes existing ones, and its value lies in the
end-to-end design for a shared academic cloud and in the measurements.

\section{Related Work}\label{sec:related}
\textbf{Academic and HPC inference services.}
OpenTela~\cite{yao2026opentela} unifies Slurm- and Kubernetes-managed clusters with a gossip-based
overlay, serves 142 models to more than 1,000 researchers with institutional
login and OpenAI compatibility, and publishes a 16-month anonymized trace
(13\,M requests, 15\,B tokens) with popularity, burstiness, reasoning-model
latency, prefix reuse, energy, and lessons. SAIA~\cite{doosthosseini2026saia}
runs a web front end on cloud VMs and LLMs as Slurm jobs, with single sign-on,
API keys, and restricted SSH access from the web server to the HPC system; it evaluates security per threat and
reports component latencies, but by design stores no prompts.
FIRST~\cite{tanikanti2025first} fronts HPC resources with Globus Auth and an
OpenAI-compatible gateway with autoscaling and ``hot nodes'' released after two
idle hours; it reports aggregate usage (8.7\,M requests, 76 users, 10\,B tokens)
without a workload characterization. CSCS~\cite{conciatore2026beyond} integrates
Alps HPC nodes into a Kubernetes control plane for managed inference, while
Slurm keeps batch training. Campus and laboratory services
report coarse usage (e.g., more than 1,000 users at Purdue~\cite{rodenbeck2025purdue})
or describe stacks and gateways~\cite{stone2025dartmouth,marwaha2025frameworks,
beltre2025sandia,trappen2025k8sslurm,rahaman2026gateway,nassar2026stream,
mithun2025aiverde}; user perception has been studied separately~\cite{hannig2026campusai}.
Table~\ref{tab:services} positions mdx-MaaS among the services whose papers we read in full.

\begin{table*}[t]
\caption{Academic inference services whose papers we read in full. ``--'' means not reported in the paper.}
\label{tab:services}
\centering\footnotesize
\setlength{\tabcolsep}{4pt}
\resizebox{\textwidth}{!}{%
\begin{tabular}{@{}llllll@{}}
\toprule
Service & Substrate / elasticity & Login & Scale reported & Per-request TTFT/TPOT & Workload analysis \\
\midrule
OpenTela~\cite{yao2026opentela} & Slurm/K8s clusters + overlay & institutional & 22 mo, 1,000+ users, 13\,M req.; 16-mo trace & partial (E2E) & yes, published trace \\
SAIA~\cite{doosthosseini2026saia} & cloud VM front + Slurm jobs & SSO (Academic Cloud) & users, req./day & component latency & coarse (users, req./day) \\
FIRST~\cite{tanikanti2025first} & HPC via Globus Compute & Globus Auth & 10 mo, 76 users, 8.7\,M req. & -- & coarse (interactive vs.\ batch) \\
Purdue~\cite{rodenbeck2025purdue} & on-prem Ollama & CILogon SSO & 1,000+ users & -- & coarse \\
CSCS~\cite{conciatore2026beyond} & Kubernetes on Alps nodes & API keys & 48 h token counts & aggregate (monitoring) & coarse (length ranges) \\
\textbf{mdx-MaaS} & IaaS VMs + Knative scale-to-zero & GakuNin SAML, mdx IdP & 13 wk, 32 users, 2.11\,M req. & yes (stream) & yes \\
\bottomrule
\end{tabular}}
\end{table*}

\textbf{Production LLM workload studies.}
Commercial traces characterize request shapes, burstiness, and caching at large
scale: Alibaba's ServeGen~\cite{xiang2025servegen}, Azure-based
BurstGPT~\cite{wang2024burstgpt}, a year-long serving trace~\cite{nixon2026yearserving},
OpenRouter metadata~\cite{aubakirova2026openrouter}, and
FineServe~\cite{zhang2026fineserve}. These traces come from commercial providers and
marketplaces (BurstGPT from a regional Azure OpenAI service provider), not from
researchers authenticated through an academic federation.

\textbf{Agentic and session-level workloads.}
Recent studies characterize agent and coding-agent traffic on serving
systems~\cite{yuan2026agentic,nixon2026sessions,liu2026copilot,zheng2026agentserving}
and KV retention under multi-turn sessions~\cite{arya2026kvresidency,li2025continuum}.
Agents are a growing share of academic traffic (Section~\ref{sec:workload}), but
their characterization is outside the scope of this paper.

\textbf{Serving mechanisms.} mdx-MaaS composes existing mechanisms:
PagedAttention and prefix caching in vLLM~\cite{kwon2023vllm}, continuous
batching, and serverless scale-to-zero~\cite{knative}; techniques such as
SGLang~\cite{zheng2024sglang}, disaggregated serving~\cite{zhong2024distserve,
patel2024splitwise,qin2025mooncake}, migration~\cite{sun2024llumnix},
multiplexing~\cite{li2023alpaserve}, fast cold
starts~\cite{fu2024serverlessllm,lou2026hydraserve}, forecast-aware
scaling~\cite{jaiswal2025sageserve}, and multi-model orchestration on
Kubernetes~\cite{vangala2025pickspin}, and engine-agnostic model hot-swapping
via GPU checkpointing~\cite{stoyanov2025swapservellm} are complementary.
We claim no new serving mechanism.

\section{Design of mdx-MaaS}\label{sec:design}
\subsection{Requirements and substrate}
Three requirements guided the design: (R1) researchers in any member institution
must be able to use the service with existing academic credentials, from scripts
as well as a chat interface; (R2) prompts and outputs must not leave the mdx
environment; and (R3) a catalog of heterogeneous open-weight models (chat and
reasoning LLMs, vision-language, OCR, embedding) must be served from a small and fixed GPU budget.

mdx-MaaS runs on mdx I~\cite{suzumura2022mdx}, which provides 40 GPU nodes with eight NVIDIA A100 GPUs each and 368
CPU nodes (Intel Xeon Platinum 8368) under VMware vSphere, with Lustre and S3-compatible storage.
The A100 GPUs assigned to mdx-MaaS have 40\,GB of memory each.
Projects receive VMs through a REST API. In mdx-MaaS one GPU VM initially held one
A100 (no MIG); later production nodes are four-GPU VMs. The largest VM (eight
A100s, 320\,GB) cannot host models of several hundred billion parameters, which
bounds the catalog.

\begin{figure}[t]
\centering
\resizebox{\columnwidth}{!}{%
\begin{tikzpicture}[
  box/.style={draw, rounded corners=2pt, align=center, font=\footnotesize, inner sep=3pt},
  pod/.style={box, fill=blue!6},
  ctl/.style={box, fill=orange!10},
  obs/.style={box, fill=green!8},
  >={Stealth[length=2mm]}]
\node[box, minimum width=8.6cm, fill=gray!8] (users) at (0,4.6)
  {Researchers: scripts, agents (OpenAI / Anthropic SDKs), chat UI (Open WebUI)};
\node[box, minimum width=4.0cm] (idp) at (-2.3,3.6) {GakuNin SAML / mdx IdP\\API keys};
\node[box, minimum width=4.2cm, fill=yellow!10] (proxy) at (2.2,3.6)
  {nginx + LLM Proxy (FastAPI)\\routing, per-key limits (429), logging};
\node[pod] (p1) at (-3.3,2.2) {vLLM\\LLM-jp-4.1};
\node[pod] (p2) at (-1.6,2.2) {vLLM\\Gemma-4 31B};
\node[pod] (p3) at (0.1,2.2) {vLLM\\gpt-oss-20b};
\node[pod] (p4) at (1.8,2.2) {vLLM\\Qwen, OCR};
\node[pod, fill=blue!3] (p5) at (3.5,2.2) {batch pods\\(CPU / GPU)};
\node[ctl, minimum width=3.6cm] (kn) at (-2.3,0.85) {Knative: 0..N pods\\scale-to-zero};
\node[ctl, minimum width=3.6cm] (vm) at (2.0,0.85) {VM tier: mdx REST API\\(automatic, later weekly manual)};
\node[box, minimum width=8.6cm, fill=gray!15] (iaas) at (0,-0.15) {mdx IaaS: A100 40\,GB GPU VMs, CPU (spot) VMs};
\node[obs, minimum width=2.2cm] (db) at (5.6,2.2) {PostgreSQL\\usage\_logs,\\vLLM spans,\\DCGM 15\,s};
\draw[->] (users.south -| idp.north) -- (idp.north);
\draw[->] (users.south -| proxy.north) -- (proxy.north);
\draw[->] (proxy.south) -- ++(0,-0.35) -| (p3.north);
\draw[->] (proxy.south) -- ++(0,-0.35) -| (p5.north);
\draw[->] (proxy.south) -- ++(0,-0.35) -| (p1.north);
\draw[dashed,->] (kn.north) -- (-2.3,1.65);
\draw[dashed,->] (vm.south) -- (2.0,0.12);
\draw[dotted,->] (proxy.east) -| (db.north);
\draw[dotted,->] (p5.east) -- (db.west);
\end{tikzpicture}}
\caption{mdx-MaaS architecture. Solid arrows: request path. Dashed: elasticity
(pods and VMs). Dotted: telemetry joined in PostgreSQL.}
\label{fig:arch}
\end{figure}
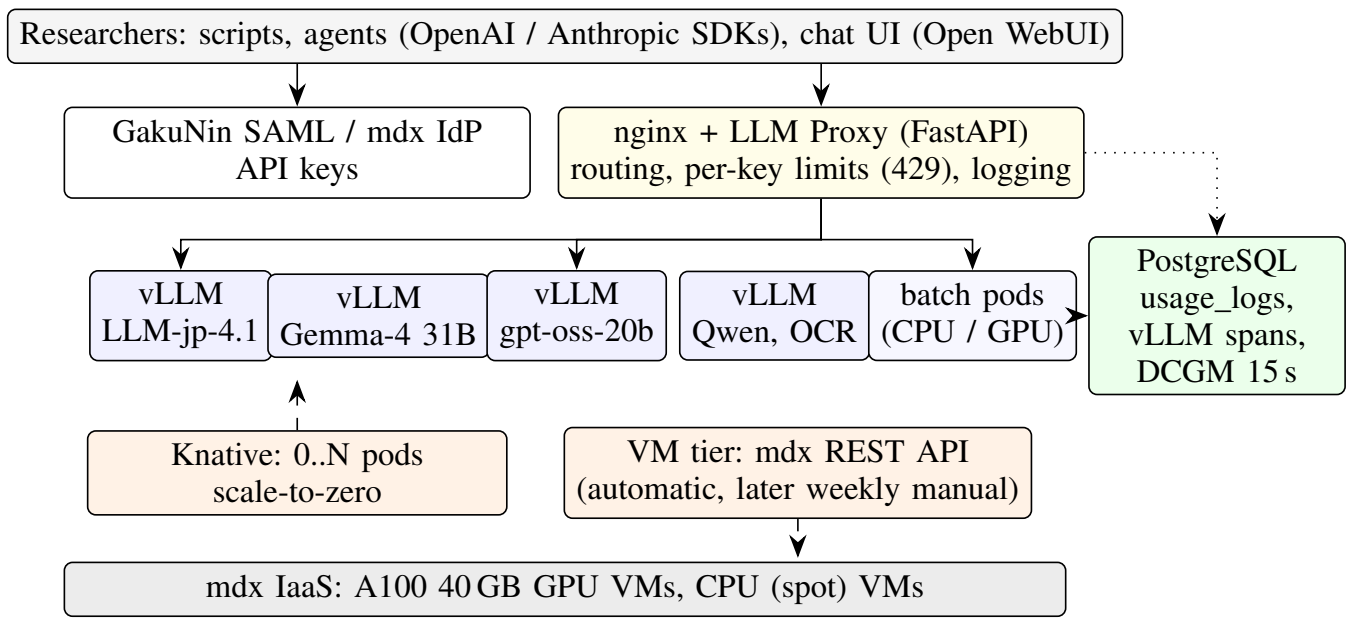

\subsection{Serving stack}
Figure~\ref{fig:arch} shows the stack. Kubernetes (k0s) runs on mdx VMs, and each
model is a Knative service~\cite{knative} whose pods run vLLM~\cite{kwon2023vllm}
on GPUs or llama.cpp on CPUs. A FastAPI \emph{LLM Proxy} behind nginx checks API
keys, routes by model name, enforces a per-key, per-model concurrency limit
(excess requests receive HTTP 429), logs every request, and optionally injects
web-search results. The proxy exposes OpenAI-compatible chat, embedding, and
batch endpoints and an Anthropic-compatible messages endpoint for coding agents.
There is no token quota; a quota was designed (20\,M tokens per three hours)
but not deployed. Batch requests follow the OpenAI Batch API format, run at lower
priority, and yield GPUs to interactive pods (preempted jobs are retried).
Table~\ref{tab:models} lists the catalog in the study window.

\begin{table}[t]
\caption{Models with production traffic in the 13-week window. Tokens are input+output.}
\label{tab:models}
\centering\footnotesize
\setlength{\tabcolsep}{3pt}
\begin{tabular}{@{}lrrr@{}}
\toprule
Model (GPUs per pod) & Requests & Tokens & Users \\
\midrule
llm-jp-4 32B-A3B thinking (2) & \num{899569} & 2.3\,B & 17 \\
DeepSeek-OCR-2 (1) & \num{580154} & 1.8\,B & 4 \\
Gemma-4 31B QAT W4A16 (1) & \num{562237} & 1.5\,B & 19 \\
gpt-oss-20b (1) & \num{36405} & 155\,M & 28 \\
Qwen3.6-27B-FP8 (1) & \num{20653} & 93\,M & 16 \\
Qwen3.8-27B (2) & \num{4193} & 40\,M & 6 \\
LLM-jp-4.1 33B thinking (2) & \num{6029} & 7.6\,M & 12 \\
LLM-jp-4.1 32B-A3B thinking (2) & \num{820} & 5.7\,M & 8 \\
LLM-jp-4.1 8B thinking (1) & \num{285} & 1.6\,M & 6 \\
\bottomrule
\end{tabular}
\end{table}

\subsection{Model catalog}
mdx-MaaS serves only open-weight models, chosen so that each fits on one to four
A100 40\,GB GPUs. In the study window (Table~\ref{tab:models}) the catalog
comprised general-purpose and reasoning LLMs (gpt-oss-20b, Gemma-4 31B with
4-bit quantization-aware weights, Qwen3.6-27B in FP8, Qwen3.8-27B, and the LLM-jp-4 and
LLM-jp-4.1 families from 8B to 33B, including a mixture-of-experts
32B-A3B variant), and DeepSeek-OCR-2 for document OCR. Vision-language models
(Qwen3-VL-8B-Instruct, earlier GLM-4.6V-Flash), embedding models (bge-m3, later
EmbeddingGemma), and speech recognition (faster-whisper large-v3) have also been
offered, and in December 2026 user-supplied LoRA adapters were added for
domain-specific OCR and translation. Larger models such as gpt-oss-120b were not
offered because four always-on GPUs per model were too costly for the fleet.
Context lengths are set per model to what fits in memory: about 32K tokens for
most models, 64K for a 32B-A3B variant at lower concurrency, about 105K for
Gemma-4 31B, but only about 30K for Qwen3.6-27B on a single GPU. The catalog
changes as models are released; it grew from eight entries at the first public
report to seven models, including an OCR model, in production by October 2026.

\subsection{Elasticity}
Elasticity has two tiers. Knative scales each model's pods between a minimum and
maximum on concurrency, down to zero after 15 minutes without requests. A VM
autoscaler reads Prometheus metrics and starts a GPU VM through the mdx REST API
when pods stay pending, and stops an empty VM when capacity is spare. A cold
start from zero pods took about five minutes; one that also boots a VM took up to
about 15 minutes, so we advised clients to set timeouts of 10--30 minutes. In
production, frequent VM starts and stops lengthened pod start times and
destabilized the API, so after the fleet was reduced from 16 to 8 GPUs in
October 2026 the operators replaced automatic VM scaling with a weekly,
human-approved VM count suggested from the utilization report. With minimum
and maximum pod counts per model (two always-on GPUs for LLM-jp-4.1 33B and one
for Gemma-4 31B; others scale to zero), a catalog whose maximum configuration
needs 18 GPUs ran on 8 GPUs, and no pod was unschedulable for lack of GPUs in
the first five days; only cold starts caused waits.

\subsection{Identity, data policy, and security}
The chat interface authenticates through a Shibboleth service provider registered
with GakuNin, requiring only the eduPersonPrincipalName attribute, and through
the mdx identity provider for mdx local accounts. API access uses per-user keys
issued after application. All inference, logs, and authentication stay inside
mdx. The terms of use, reviewed by external lawyers, allow logs to be used for
service improvement and research, restrict direct inspection of content to
legitimate needs, publish only non-identifying statistics, and provide an
opt-out from third-party provision. Content analysis in this paper is performed
by an LLM over sampled requests; humans do not read prompts, and categories and
topic names are LLM paraphrases. Security assessments (web vulnerability scans
of development hosts with the operator's consent, and static and dynamic analysis
of the proxy) led to hardening such as stricter CORS and hidden error details;
we describe security only at this design level.

\subsection{Telemetry}
Every request is logged in PostgreSQL (\texttt{usage\_logs}) with model, key,
token counts, end-to-end time (proxy receipt to final byte), and, for streamed
requests, TTFT and TPOT. vLLM exports OpenTelemetry~\cite{otel} spans with
time in queue, prefill, and decode, joined to requests via W3C
\texttt{traceparent}~\cite{w3ctrace}. vLLM metrics (KV-cache usage, running and
waiting requests, preemptions, prefix-cache hits) and DCGM GPU counters
(utilization, energy) are sampled every 15\,s, but only while a model has
received a request in the last five minutes, so that monitoring does not keep
scaled-to-zero models awake. Automated weekly, four-week, and 13-week reports
are generated from these tables for the operators; the analyses in this paper
are computed from the same tables for the 13 weeks ending 2026-11-29.

\section{Deployment History}\label{sec:history}
Development started on mdx in December 2024. A public beta with API keys,
limits, monitoring, and GakuNin chat opened on 2026-01-19; the Batch API was
added in February, LLM-jp-4 and web search in April--May, the Anthropic-compatible
API and prefix caching in June, per-key limits and observability in September,
and LLM-jp-4.1 on 2026-10-16. The service was announced to the LLM-jp community
in July and was selected by LLM-jp as its inference platform in September. The
production fleet grew to 16 GPUs in September and was reduced to 8 GPUs in
October for cost. Table~\ref{tab:growth} shows monthly adoption.

\begin{table}[t]
\caption{Monthly external usage, 2026 (operations-team key excluded).}
\label{tab:growth}
\centering\footnotesize
\setlength{\tabcolsep}{3.5pt}
\resizebox{\columnwidth}{!}{%
\begin{tabular}{@{}lrrrrrrrrrrr@{}}
\toprule
 & Jan & Feb & Mar & Apr & May & Jun & Jul & Aug & Sep & Oct & Nov$^\dagger$ \\
\midrule
Users & 3 & 3 & 5 & 10 & 9 & 11 & 12 & 21 & 11 & 20 & 21 \\
Inst. & 2 & 2 & 3 & 3 & 6 & 7 & 8 & 9 & 8 & 14 & 14 \\
Tokens & .4M & 1.8M & 5.9M & 403M & 13M & 23M & 331M & 685M & 4.5B & 915M & 416M \\
\bottomrule
\end{tabular}}\\[2pt]
{\footnotesize January to the 14th; $^\dagger$November to the 29th.}
\end{table}

Monthly users grew from 3 to about 20 and institutions from 2 to 14. Monthly
token volume fluctuates by an order of magnitude because individual bulk jobs
(e.g., document OCR) start and finish within weeks; we
therefore report adoption by users and institutions rather than by a growth rate
of tokens.

\section{Production Workload}\label{sec:workload}
\subsection{Volume and model mix}
In the 13 weeks from 2026-08-31 to 2026-11-29 the service received 2,114,017
requests (2,097,375 chat and 16,642 batch) carrying 5.9\,B tokens (54\% input)
from 32 users, one of them the operations team's evaluation key (0.8\% of
tokens). The error rate was 2.5\% (53,882 requests); 3,243 requests failed only
because of non-existent model names (28 distinct names, e.g., names of commercial
models), suggesting that clients configured for commercial APIs are pointed at
the service with few changes. Nearly every user tried gpt-oss-20b (28 of 31
external users), whereas three models
(llm-jp-4 32B-A3B, DeepSeek-OCR-2, and Gemma-4 31B) carried 95\% of tokens,
reflecting a few large batch jobs such as document OCR.

\subsection{What researchers ask}
We classified a stratified sample of 3,359 successful chat requests (at most 100
per latency bin, at most five per user) with Gemma-4 31B through our own batch
API and reweighted by bin size (0\% unparseable outputs).
Research and academic support (reading papers, planning experiments, discussion)
accounts for 23\% of requests, programming 15\%, summarization and extraction
10\%, question answering 10\%, image and document reading 8\%, conversation and
role-play 7\%, test or benchmark inputs 7\%, data analysis 5\%, writing 5\%, agent
intermediate steps 4\%, and translation 3\%. Requests are overwhelmingly
programmatic: in latency bins up to 120\,s, scripts issued 70--96\% of requests.
A topic map (embeddings, $k$-means with $k=12$, silhouette 0.41) shows large
clusters such as comparison of peer-review outcomes and materials-database
analysis with hypothesis generation; four of the 12 clusters come from two or
fewer users, i.e., bulk research jobs.

\subsection{Request shape and latency}
The median end-to-end (E2E) time of successful chat requests was 24.8\,s, the
90th percentile 143.5\,s, and the 99th 996.6\,s; 21.2\% took longer than 60\,s.
Latency differs by model mainly through output length: gpt-oss-20b had a median
of 2.2\,s, Gemma-4 31B 4.6\,s, llm-jp-4 32B-A3B (thinking) 42.4\,s, and
Qwen3.6-27B-FP8 49.3\,s, the last with a 90th percentile of 1,294\,s. In the
90--120\,s bin, dominated by OCR, 61.5\% of responses were truncated at
\texttt{max\_tokens}. Only 10,286 requests were streamed and therefore have TTFT
and TPOT: the median TTFT was 0.09\,s (90th: 0.49\,s), and median TPOT ranged
from 5\,ms (gpt-oss-20b) to 31\,ms (LLM-jp-4.1 33B). Scale-to-zero is visible in
the tail: for LLM-jp-4.1 32B-A3B, median TTFT was 0.12\,s but the 90th
percentile was 1,338\,s.

\begin{figure}[t]
\centering
\includegraphics[width=\columnwidth]{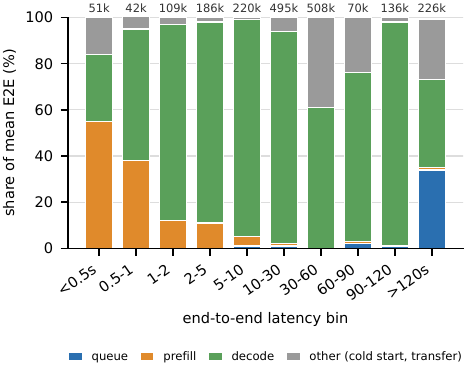}
\caption{Where time goes. Mean shares of queue, prefill, decode, and other
(E2E minus vLLM time: cold start and transfer) per E2E bin, for 1,658,193
span-matched requests (81.1\% of successful chat requests). Numbers above bars:
requests per bin.}
\label{fig:decomp}
\end{figure}

\subsection{Where time goes}
Figure~\ref{fig:decomp} decomposes E2E time using vLLM spans. Sub-second requests
are prefill-heavy (55\% prefill below 0.5\,s); from 1 to 120\,s, decode accounts
for 61--97\% of time; queueing is negligible except in the slowest bin. Requests
over 120\,s (mean 525\,s) spent 34\% of their time queued and 26\% outside vLLM,
which includes waiting for a scaled-to-zero model to start. The 30--60\,s bin has
39\% ``other'' time: these requests largely target llm-jp-4 32B-A3B, whose
interactive pods were frequently starting.
The busiest hour was Monday 08:00 (mean 5.2 running requests across models) and
waiting was most frequent on Thursday at 04:00 (15.6\% of samples), when batch
scripts ran.

\section{Resource Efficiency}\label{sec:efficiency}
\begin{figure}[t]
\centering
\includegraphics[width=\columnwidth]{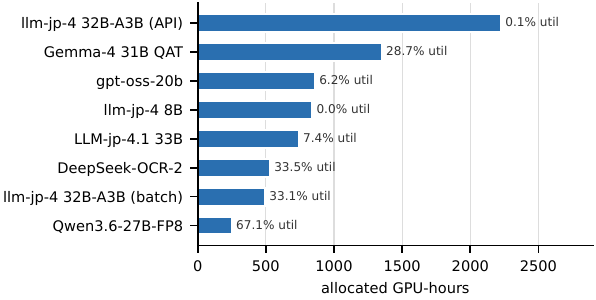}
\caption{Allocated GPU-hours (pod Ready time $\times$ GPUs per pod) and mean GPU utilization (DCGM) per model service
over 12 weeks with Prometheus data. Total: 7,514 GPU-hours,
mean 3.44 of 16 GPUs.}
\label{fig:gpu}
\end{figure}

\textbf{Allocation versus use.} Over 12 weeks of Prometheus data, pods were Ready
for 7,514 GPU-hours, an average of 3.44 of the 16 GPUs (Fig.~\ref{fig:gpu}).
Utilization varied by two orders of magnitude: the interactive llm-jp-4 32B-A3B
service held 2,228 GPU-hours at 0.1\% mean utilization because one pod was kept
warm for a community launch, whereas Qwen3.6-27B-FP8 ran at 67\% and its batch
variant at 91\%. GPU board energy over the 13 weeks was 1,372\,kWh (mean
8.17\,kW) at 12\% mean utilization; 442\,kWh (32\%) was drawn by GPUs with no pod,
i.e., VMs kept running between scale-to-zero events. On an IaaS cloud, GPUs
are allocated per VM, so scaling a model to zero releases the pod but not the
GPU: idle energy is decided at the VM level, not by Knative. Energy per million tokens
(where pod labels exist) ranged from 2\,Wh for OCR and 18\,Wh for llm-jp-4
32B-A3B to 404\,Wh for Qwen3.6-27B-FP8; 44\% of energy lacked pod labels and is
excluded from these ratios.

\textbf{Engine pressure.} Table~\ref{tab:engine} shows engine state while models
were active. Most models ran with low KV-cache occupancy and almost no waiting.
Qwen3.6-27B-FP8, limited to about 30K tokens of context on a single 40\,GB GPU,
had median KV usage of 40\% (90th: 91\%), waiting requests in 33.9\% of samples,
and 361,548 preemptions (a reference value, as counters reset across pods).
Pressure is thus concentrated in a model whose memory footprint barely fits the
GPU, not spread across the fleet. Prefix-cache hit rates were 27--65\% for chat
models and 0\% for OCR.

\begin{table}[t]
\caption{Engine state while active (vLLM metrics every 15\,s, 12 of 13 weeks).
Preemption counts marked $^*$ are reference values (counter resets).}
\label{tab:engine}
\centering\footnotesize
\setlength{\tabcolsep}{2.5pt}
\begin{tabular}{@{}lrrrrr@{}}
\toprule
Model & Active & KV p50/p90 & Waiting & Preempt. & Prefix hit \\
\midrule
Gemma-4 31B & 26\% & 9/79\% & 11.2\% & 922$^*$ & 60\% \\
DeepSeek-OCR-2 & 25\% & 3/6\% & 0.0\% & 0 & 0\% \\
llm-jp-4 32B-A3B & 16\% & 1/17\% & 0.3\% & 40,543$^*$ & 27\% \\
gpt-oss-20b & 11\% & 1/2\% & 0.0\% & 0$^*$ & 65\% \\
Qwen3.6-27B-FP8 & 9\% & 40/91\% & 33.9\% & 361,548$^*$ & 33\% \\
LLM-jp-4.1 33B & 6\% & 1/7\% & 0.1\% & 2 & 54\% \\
\bottomrule
\end{tabular}
\end{table}

\section{Capacity Planning for Model Choice}\label{sec:capacity}
When LLM-jp-4.1 was released, the operators had to choose between the dense
33B model and the mixture-of-experts 32B-A3B (3.8B active parameters per token).
Both were tested on one pod of two A100s (tensor parallel 2, at most 32
concurrent sequences) with a closed-loop load of short chat (50\%), long
summarization (25\%), JGPQA (20\%), and Omni-MATH (5\%) requests without output
caps, in the development environment in October 2026.

\begin{table}[t]
\caption{Capacity per two-GPU pod and accuracy (development tests, Oct.~2026).
Concurrency = concurrent requests whose median completion is within the limit.}
\label{tab:capacity}
\centering\footnotesize
\setlength{\tabcolsep}{3pt}
\resizebox{\columnwidth}{!}{%
\begin{tabular}{@{}lrr@{}}
\toprule
 & 33B (dense) & 32B-A3B (MoE) \\
\midrule
Concurrency within 5\,min, mixed load & 75 & 230 \\
\quad short chat only & 514 & 698 \\
\quad long summarization only & 43 & 195 \\
GPUs for 1,000 concurrent within 5\,min & 28 (p50), 82 (p95) & 10--14 \\
JGPQA / Omni-MATH-JP accuracy (100 items) & 0.68 / 0.59 & 0.50 / 0.49 \\
BFCL / $\tau^2$-bench (vs. LLM-jp-4: 0\% / 10--15\%) & $\sim$86\% / 53\% & $\sim$86\% / $\sim$58\% \\
\bottomrule
\end{tabular}}
\end{table}

Table~\ref{tab:capacity} summarizes the trade-off: the MoE model sustains about
three times the concurrency within five minutes on mixed load and four times on
long summarization, while the dense model is more accurate on reasoning
benchmarks. Serving 1,000 concurrent requests within five minutes would need
28 GPUs (median) to 82 GPUs (95th percentile) with the dense model, but 10--14
with the MoE model. The operators therefore serve both: the 33B model always on
for quality, and the 32B-A3B model scaled to zero and used for batch throughput.
Both LLM-jp-4.1 models raised function-calling accuracy (BFCL) from 0\% for
LLM-jp-4 to about 86\%, which makes them usable by tool-calling clients such as coding agents.

\section{Lessons for Operators}\label{sec:lessons}
\textbf{L1: Plan for scripted bulk jobs, not chat.} With 70--96\% of requests
from scripts, capacity and fairness are dominated by bulk research jobs that
start and stop within weeks. Per-key concurrency limits (HTTP 429) were
sufficient to protect interactive users; a token quota was not needed in our window.

\textbf{L2: Idle capacity, not load, is the main cost.} Mean utilization of 12\%
and 32\% of energy on GPUs hosting no model mean that VM-level consolidation
matters more than per-request speed. Scale-to-zero of pods alone does not save
energy if VMs stay up.

\textbf{L3: Scale-to-zero shows up in the tail.} Cold starts of 5--15 minutes
appear as 99th-percentile latencies and as ``other'' time beyond 120\,s;
clients and agents need long timeouts, and frequently used models deserve a
warm pod.

\textbf{L4: Memory pressure follows the model that barely fits.} Queueing and
preemption concentrated in the one model operated near the memory limit of a
40\,GB GPU; on older GPUs, context limits per model are an operational knob.

\textbf{L5: MoE models change the sizing arithmetic.} On two A100s the 32B-A3B
model served three times the concurrency of the dense 33B; for a community of
1,000 concurrent users this is the difference between 10--14 and 28--82 GPUs.

\textbf{L6: Automation that destabilizes service is worse than a weekly human
decision.} Automatic VM scaling was replaced by a weekly human-approved VM count
derived from the utilization report, with no GPU shortages observed after the
change.

\section{Limitations}\label{sec:limits}
The workload reflects an early stage of the service: 32 users over 13 weeks,
in which a few large batch jobs account for much of the token volume. The
statistics will change as the number of users and institutions grows, and
services with other user populations may see different request mixes. TTFT and TPOT exist only for 10,286 streamed
requests; spans matched 81.1\% of successful chat requests; engine and GPU data
cover 12 of 13 weeks; and 44\% of GPU energy lacks pod labels. Capacity tests
were run in the development environment with a closed-loop load, and the
two-pod figures are linear extrapolations. We did not measure the two-tier
autoscaler end to end, nor compare against other services on the same workload.
Cold-start durations are taken from operator guidance, not measured distributions.

\section{Conclusion}
mdx-MaaS shows that a national IaaS cloud can offer a catalog of open-weight
models to researchers across institutions with federated login and
OpenAI- and Anthropic-compatible APIs. Its production records show script-driven demand
from bulk research jobs, idle energy set by VM-level rather than model-level
decisions, latency tails set by decode and cold starts, and memory pressure in a
single model operated near its memory limit, while capacity tests showed that a
mixture-of-experts model triples sustainable concurrency on the same GPUs. Next
steps are to automate VM-count decisions from the weekly reports, to reduce idle
GPU energy by consolidating VMs between scale-to-zero events, and to publish an
anonymized version of the request trace.

\appendix
\section*{Appendix: 2025 microbenchmarks}
These measurements were taken in 2025 on an earlier software stack, before the
production window, with pods pre-started (no autoscaling). On one A100 40\,GB VM,
gpt-oss-20b summarization (6,136-token input) reached 1,116, 2,869, 5,609, and
11,821 output tokens/s at 1, 4, 16, and 64 concurrent requests. The best CPU
configuration (llama.cpp, 16 cores $\times$ 8) reached 438 tokens/s, a gap of
about $27\times$ consistent with the ratio of peak FLOPS (312 vs.\ 11.7 TFLOPS).
For 20 question-answering prompts (about 1,000 tokens in and out), gpt-oss-20b
latency on GPU was 6.6\,s at concurrency 1 and 18.6\,s at 64; a commercial
reference (o3-mini) took 9.6\,s at 104 tokens/s.

\balance
\bibliographystyle{IEEEtran}
\bibliography{refs}

\begin{thebibliography}{10}
\providecommand{\url}[1]{#1}
\csname url@samestyle\endcsname
\providecommand{\newblock}{\relax}
\providecommand{\bibinfo}[2]{#2}
\providecommand{\BIBentrySTDinterwordspacing}{\spaceskip=0pt\relax}
\providecommand{\BIBentryALTinterwordstretchfactor}{4}
\providecommand{\BIBentryALTinterwordspacing}{\spaceskip=\fontdimen2\font plus
\BIBentryALTinterwordstretchfactor\fontdimen3\font minus
  \fontdimen4\font\relax}
\providecommand{\BIBforeignlanguage}[2]{{%
\expandafter\ifx\csname l@#1\endcsname\relax
\typeout{** WARNING: IEEEtran.bst: No hyphenation pattern has been}%
\typeout{** loaded for the language `#1'. Using the pattern for}%
\typeout{** the default language instead.}%
\else
\language=\csname l@#1\endcsname
\fi
#2}}
\providecommand{\BIBdecl}{\relax}
\BIBdecl

\bibitem{yao2026opentela}
\BIBentryALTinterwordspacing
X.~Yao, Y.~Jiang, I.~Badanin, Q.~Hu, R.~M. Smith, B.~Yuan, I.~Schlag,
  E.~Yoneki, and A.~Klimovic, ``{OpenTela: Unifying Decentralized Computing
  Resources for Heterogeneous LLM Serving},'' in \emph{Proceedings of the 20th
  USENIX Symposium on Operating Systems Design and Implementation (OSDI 26)},
  2026. [Online]. Available:
  \url{https://www.usenix.org/system/files/osdi26-yao.pdf}
\BIBentrySTDinterwordspacing

\bibitem{doosthosseini2026saia}
A.~Doosthosseini, J.~Decker, H.~Nolte, and J.~M. Kunkel, ``{SAIA: a seamless
  Slurm-native solution for HPC-based services},'' \emph{The Journal of
  Supercomputing}, 2026.

\bibitem{tanikanti2025first}
A.~Tanikanti, B.~Côté, Y.~Guo, L.~Chen, N.~Saint, R.~Chard, K.~Raffenetti,
  R.~Thakur, T.~Uram, I.~Foster, M.~E. Papka, and V.~Vishwanath, ``{FIRST:
  Federated Inference Resource Scheduling Toolkit for Scientific AI Model
  Access},'' in \emph{Proceedings of the SC '25 Workshops of the International
  Conference for High Performance Computing, Networking, Storage and Analysis},
  2025.

\bibitem{conciatore2026beyond}
D.~Conciatore, E.~Oggian, F.~D. Forno, S.~Schuppli, J.~Tissieres,
  J.~VandeVondele, and M.~Martinasso, ``{Beyond Pre-Training: The Full
  Lifecycle of Foundation Models on HPC Systems},'' arXiv preprint, 2026.

\bibitem{rodenbeck2025purdue}
S.~Rodenbeck, E.~Gough, A.~M.~K. Sangeetha, Ashish, M.~Ahlawat, V.~K.~K.
  Ragavan, A.~Muthukumar, and A.~Ahmad, ``{Providing On-Prem GenAI Inference
  Services to a Campus Community},'' in \emph{Practice and Experience in
  Advanced Research Computing 2025: The Power of Collaboration (PEARC '25)},
  2025, pp. 1--4.

\bibitem{suzumura2022mdx}
T.~Suzumura, A.~Sugiki, H.~Takizawa, A.~Imakura, H.~Nakamura, K.~Taura,
  T.~Kudoh, T.~Hanawa, Y.~Sekiya, H.~Kobayashi, S.~Matsushima, Y.~Kuga,
  R.~Nakamura, R.~Jiang, J.~Kawase, M.~Hanai, H.~Miyazaki, T.~Ishizaki,
  D.~Shimotoku, D.~Miyamoto, K.~Aida, A.~Takefusa, T.~Kurimoto, K.~Sasayama,
  N.~Kitagawa, I.~Fujiwara, Y.~Tanimura, T.~Aoki, T.~Endo, S.~Ohshima,
  K.~Fukazawa, S.~Date, and T.~Uchibayashi, ``{mdx: A Cloud Platform for
  Supporting Data Science and Cross-Disciplinary Research Collaborations},'' in
  \emph{Proc. 2022 IEEE Intl Conf on Dependable, Autonomic and Secure
  Computing, Intl Conf on Pervasive Intelligence and Computing, Intl Conf on
  Cloud and Big Data Computing, Intl Conf on Cyber Science and Technology
  Congress (DASC/PiCom/CBDCom/CyberSciTech)}, 2022, pp. 1--7.

\bibitem{stone2025dartmouth}
S.~Stone, J.~Crossett, T.~Luker, L.~Leligdon, W.~Cowen, and C.~Darabos,
  ``{Dartmouth Chat - Deploying an Open-Source LLM Stack at Scale},'' in
  \emph{Practice and Experience in Advanced Research Computing 2025 (PEARC
  '25)}, 2025.

\bibitem{marwaha2025frameworks}
Marwaha, Zhou, Day, Dabholkar, and V.~Kindratenko, ``{Frameworks for Large
  Language Model Serving in HPC Environments},'' in \emph{Proceedings of the SC
  '25 Workshops}, 2025.

\bibitem{beltre2025sandia}
A.~M. Beltre, J.~Ogden, and K.~Pedretti, ``{Experience Deploying Containerized
  GenAI Services at an HPC Center},'' in \emph{Proceedings of the SC '25
  Workshops}, 2025.

\bibitem{trappen2025k8sslurm}
T.~Trappen, Ke{\ss}ler, Pabel, Achter, and S.~Wesner, ``{Automated Dynamic AI
  Inference Scaling on HPC-Infrastructure: Integrating Kubernetes, Slurm and
  vLLM},'' in \emph{Proceedings of the 1st International Workshop on Next-Gen
  Middleware for MLOps in Distributed Systems}, 2025.

\bibitem{rahaman2026gateway}
R.~O. Rahaman, F.~Liu, P.~Shah, K.~J. Suda, M.~Guidry, M.~W. Weiner, J.~S.
  Young, and A.~Metts, ``{Service-Oriented Architecture for an On-Premises AI
  Gateway Without an On-Premises Cloud},'' in \emph{Practice and Experience in
  Advanced Research Computing (PEARC '26)}, 2026.

\bibitem{nassar2026stream}
A.~Nassar, S.~Mohr, L.~Apanasevich, and H.~Sharma, ``{STREAM: Multi-Tier LLM
  Inference Middleware with Dual-Channel HPC Token Streaming},'' in
  \emph{Practice and Experience in Advanced Research Computing (PEARC '26)},
  2026.

\bibitem{mithun2025aiverde}
P.~Mithun, E.~Noriega-Atala, N.~Merchant, and E.~Skidmore, ``{A Gateway for
  Egalitarian Access to LLM Based Resources},'' in \emph{Artificial
  Intelligence in Education. Posters and Late Breaking Results, Workshops and
  Tutorials, Industry and Innovation Tracks, Practitioners, Doctoral
  Consortium, Blue Sky, and WideAIED (AIED 2025), Communications in Computer
  and Information Science}, 2025, pp. 137--146.

\bibitem{hannig2026campusai}
L.~Hannig, A.~Bush, M.~Aksoy, T.~Trappen, S.~Becker, and G.~Ontrup, ``{Campus
  AI vs. Commercial AI: Comparing How Students and Employees Perceive their
  University's LLM Chatbot vs. ChatGPT},'' in \emph{Proceedings of the 2026 CHI
  Conference on Human Factors in Computing Systems}, 2026.

\bibitem{xiang2025servegen}
\BIBentryALTinterwordspacing
Y.~Xiang, X.~Li, K.~Qian, Y.~Zhang, W.~Yu, E.~Zhai, X.~Jin, and J.~Zhou,
  ``{ServeGen: Workload Characterization and Generation of Large Language Model
  Serving in Production},'' in \emph{Proceedings of the 23rd USENIX Symposium
  on Networked Systems Design and Implementation (NSDI 26)}, 2026, pp.
  1845--1859. [Online]. Available:
  \url{https://www.usenix.org/conference/nsdi26/presentation/xiang-servegen}
\BIBentrySTDinterwordspacing

\bibitem{wang2024burstgpt}
Y.~Wang, Y.~Chen, Z.~Li, X.~Kang, Y.~Fang, Y.~Zhou, Y.~Zheng, Z.~Tang, X.~He,
  R.~Guo, X.~Wang, Q.~Wang, A.~C. Zhou, and X.~Chu, ``{BurstGPT: A Real-World
  Workload Dataset to Optimize LLM Serving Systems},'' in \emph{Proceedings of
  the 31st ACM SIGKDD Conference on Knowledge Discovery and Data Mining V.2},
  2025, pp. 5831--5841.

\bibitem{nixon2026yearserving}
W.~Nixon, J.~Durbin, F.~Standhartinger, H.~S. Gunawi, and J.~Yang, ``{A Year in
  LLM Serving: Workload Evolution, Caching and Load-Balancing},'' arXiv
  preprint, 2026.

\bibitem{aubakirova2026openrouter}
M.~Aubakirova, A.~Atallah, C.~Clark, J.~Summerville, and A.~Midha, ``{State of
  AI: An Empirical 100 Trillion Token Study with OpenRouter},'' arXiv preprint,
  2026.

\bibitem{zhang2026fineserve}
T.~Zhang, S.~Huang, M.~Wang, Y.~Zhao, X.~Wang, and W.~Wang, ``{FineServe: A
  Fine-Grained Dataset and Characterization of Global LLM Serving Workloads},''
  arXiv preprint, 2026.

\bibitem{yuan2026agentic}
Y.~Yuan, A.~Nayak, S.~Kundu, and N.~Talati, ``{Agentic AI Workload
  Characterization},'' in \emph{2026 IEEE International Symposium on Workload
  Characterization (IISWC)}, 2026.

\bibitem{nixon2026sessions}
W.~Nixon, M.~Tian, Y.~Zheng, H.~S. Gunawi, and J.~Yang, ``{A Large-Scale
  Characterization of Human-Driven Agentic Workloads},'' arXiv preprint, 2026.

\bibitem{liu2026copilot}
B.~Liu, H.~Qiu, Íñigo Goiri, R.~Fonseca, R.~Bianchini, and E.~Choukse,
  ``{Agentic Coding in the Wild: Characterizing GitHub Copilot Traces at
  Production Scale},'' arXiv preprint, 2026.

\bibitem{zheng2026agentserving}
Y.~Zheng, J.~Jiang, D.~Zhu, Z.~Tan, Y.~Tian, T.~Wang, and M.~Yu, ``{Semantics,
  Workflows, and Infrastructure: Understanding Agent Serving at Production
  Scale},'' arXiv preprint, 2026.

\bibitem{arya2026kvresidency}
M.~Arya, A.~Bari, A.~Parayil, Y.~Simmhan, R.~S. Amant, V.~Rühle, and
  S.~Rajmohan, ``{Understanding KV Residency in Production-Scale Agentic LLM
  Workloads},'' arXiv preprint, 2026.

\bibitem{li2025continuum}
H.~Li, R.~He, Q.~Mang, Q.~Zhang, H.~Mao, X.~Chen, H.~Zhou, H.~Zhang, A.~Cheung,
  J.~Gonzalez, and I.~Stoica, ``{Continuum: Efficient and Robust Multi-Turn LLM
  Agent Scheduling with KV Cache Time-to-Live},'' arXiv preprint, 2025.

\bibitem{kwon2023vllm}
W.~Kwon, Z.~Li, S.~Zhuang, Y.~Sheng, L.~Zheng, C.~H. Yu, J.~E. Gonzalez,
  H.~Zhang, and I.~Stoica, ``{Efficient Memory Management for Large Language
  Model Serving with PagedAttention},'' in \emph{Proceedings of the 29th
  Symposium on Operating Systems Principles (SOSP)}, 2023.

\bibitem{knative}
``{Knative},'' \url{https://knative.dev/}, 2026.

\bibitem{zheng2024sglang}
L.~Zheng, L.~Yin, Z.~Xie, C.~Sun, J.~Huang, C.~H. Yu, S.~Cao, C.~Kozyrakis,
  I.~Stoica, J.~E. Gonzalez, C.~Barrett, and Y.~Sheng, ``{SGLang: Efficient
  Execution of Structured Language Model Programs},'' in \emph{Advances in
  Neural Information Processing Systems 37 (NeurIPS 2024)}, 2024, pp.
  62\,557--62\,583.

\bibitem{zhong2024distserve}
Y.~Zhong, S.~Liu, J.~Chen, J.~Hu, Y.~Zhu, X.~Liu, X.~Jin, and H.~Zhang,
  ``{DistServe: Disaggregating Prefill and Decoding for Goodput-optimized Large
  Language Model Serving},'' in \emph{18th USENIX Symposium on Operating
  Systems Design and Implementation (OSDI 24)}, 2024.

\bibitem{patel2024splitwise}
P.~Patel, E.~Choukse, C.~Zhang, A.~Shah, Íñigo Goiri, S.~Maleki, and
  R.~Bianchini, ``{Splitwise: Efficient generative LLM inference using phase
  splitting},'' in \emph{2024 ACM/IEEE 51st Annual International Symposium on
  Computer Architecture (ISCA)}, 2024, pp. 118--132.

\bibitem{qin2025mooncake}
R.~Qin, Z.~Li, W.~He, M.~Zhang, Y.~Wu, W.~Zheng, and X.~Xu, ``{Mooncake: A
  KVCache-centric Disaggregated Architecture for LLM Serving},'' in \emph{23rd
  USENIX Conference on File and Storage Technologies (FAST 25)}, 2025.

\bibitem{sun2024llumnix}
B.~Sun, Z.~Huang, H.~Zhao, W.~Xiao, X.~Zhang, Y.~Li, and W.~Lin, ``{Llumnix:
  Dynamic Scheduling for Large Language Model Serving},'' in \emph{18th USENIX
  Symposium on Operating Systems Design and Implementation (OSDI 24)}, 2024.

\bibitem{li2023alpaserve}
Z.~Li, L.~Zheng, Y.~Zhong, V.~Liu, Y.~Sheng, X.~Jin, Y.~Huang, Z.~Chen,
  H.~Zhang, J.~E. Gonzalez, and I.~Stoica, ``{AlpaServe: Statistical
  Multiplexing with Model Parallelism for Deep Learning Serving},'' in
  \emph{17th USENIX Symposium on Operating Systems Design and Implementation
  (OSDI 23)}, 2023.

\bibitem{fu2024serverlessllm}
Y.~Fu, L.~Xue, Y.~Huang, A.-O. Brabete, D.~Ustiugov, Y.~Patel, and L.~Mai,
  ``{ServerlessLLM: Low-Latency Serverless Inference for Large Language
  Models},'' in \emph{18th USENIX Symposium on Operating Systems Design and
  Implementation (OSDI 24)}, 2024.

\bibitem{lou2026hydraserve}
\BIBentryALTinterwordspacing
C.~Lou, S.~Qi, C.~Jin, D.~Nie, H.~Yang, Y.~Ding, X.~Liu, and X.~Jin,
  ``{HydraServe: Minimizing Cold Start Latency for Serverless LLM Serving in
  Public Clouds},'' in \emph{Proceedings of the 23rd USENIX Symposium on
  Networked Systems Design and Implementation (NSDI 26)}, 2026, pp. 415--430.
  [Online]. Available:
  \url{https://www.usenix.org/conference/nsdi26/presentation/lou}
\BIBentrySTDinterwordspacing

\bibitem{jaiswal2025sageserve}
S.~Jaiswal, K.~Jain, Y.~Simmhan, A.~Parayil, A.~Mallick, R.~Wang, R.~S. Amant,
  C.~Bansal, V.~R{\"u}hle, A.~Kulkarni, S.~Kofsky, and S.~Rajmohan,
  ``{SageServe: Optimizing LLM Serving on Cloud Data Centers with Forecast
  Aware Auto-Scaling},'' \emph{ACM SIGMETRICS Performance Evaluation Review},
  pp. 232--234, 2026.

\bibitem{vangala2025pickspin}
B.~P. Vangala and T.~Malik, ``{Efficient Multi-Model Orchestration for
  Self-Hosted Large Language Models},'' arXiv preprint, 2025.

\bibitem{stoyanov2025swapservellm}
R.~Stoyanov, V.~Spi{\v{s}}akov{\'a}, A.~Reber, W.~Armour, M.~Copik, and
  R.~Bruno, ``{Engine-Agnostic Model Hot-Swapping for Cost-Effective LLM
  Inference},'' in \emph{Proceedings of the SC '25 Workshops of the
  International Conference for High Performance Computing, Networking, Storage
  and Analysis}, 2025, pp. 114--125.

\bibitem{otel}
``{OpenTelemetry Specification},''
  \url{https://opentelemetry.io/docs/specs/otel/}, 2026.

\bibitem{w3ctrace}
{W3C}, ``{Trace Context, W3C Recommendation},''
  \url{https://www.w3.org/TR/trace-context/}, 2021.

\end{thebibliography}

\end{document}